\documentclass[10pt, prb, secnumarabic, showpacs, amsmath,amssymb, nofootinbib, longbibliography, aps, noeprint, superscriptaddress]{revtex4-2}
\usepackage{graphicx, xcolor, hyperref}
\usepackage{orcidlink}
\usepackage{amsmath, amssymb}
\usepackage{bm}
\usepackage{xcolor}
\usepackage{braket}

\begin{abstract}
	\textcolor{black}{Disordered zigzag graphene nanoribbons and two-leg electron ladders exhibit finite topological entanglement entropy and localized semionic fractional charges $\pm e/2$, providing evidence for intrinsic topological order. Since intrinsic topological order is generally associated with an emergent gauge structure, whether such a gauge structure underlies the topological order in these nanostructures has remained an open question.} Here we numerically uncover an emergent \(\mathbb Z_2\) gauge structure in the bond correlations, suggesting a deeper connection between these nanostructures and quantum spin liquids that exhibit the same \(\mathbb Z_2\) gauge structure. Bond signs transform as \(\mathbb Z_2\) link variables: individual signs are gauge dependent, whereas products around closed paths are gauge invariant. \textcolor{black}{In two-leg ladders, a composite gauge-invariant figure-eight product distinguishes regions hosting localized fractional charges from their surroundings, revealing a spatial correlation between fractionalization and the emergent \(\mathbb Z_2\) bond structure. Triangular bond products provide complementary local gauge-invariant diagnostics, with analogous behavior observed in disordered zigzag graphene nanoribbons.} Finally, we propose a phenomenological gauge-invariant dynamical extension in which the \(\mathbb Z_2\) link variables acquire quantum fluctuations.
\end{abstract}

\begin{document}

\title{Emergent $\mathbb{Z}_2$ Gauge Structure in Disordered Electron Ladders and Graphene Nanoribbons}

\author{S.-R. Eric Yang\,\orcidlink{0000-0003-3377-1859}}
\thanks{Author to whom correspondence should be addressed. Email: eyang812@gmail.com}

\affiliation{Department of Physics, Korea University, Seoul 02841, Republic of Korea}

\author{Hyun Cheol Lee\,\orcidlink{0000-0003-1352-8851}}
\affiliation{Department of Physics, Sogang University, Seoul 04107, Republic of Korea}

\author{Hoang-Anh Le\,\orcidlink{0000-0002-1668-8984}}

\affiliation{Center for Quantum Nanoscience, Institute for Basic Science,
	Seoul 03760, Republic of Korea}

\affiliation{Ewha Womans University,
Seoul 03760, Republic of Korea}

\maketitle

\section{Introduction}
\label{Introduction}

 Unlike strictly one-dimensional systems, which do not support intrinsic topological order in the usual sense, quasi-one-dimensional systems with a finite transverse structure can, under appropriate conditions, host intrinsically topologically ordered phases~\cite{wen1990,fradkin2021,yang2023} supporting anyonic fractionalized excitations~\cite{leinaas1977,wilczek1982,haldane1991}. A fundamental question is whether such topologically ordered phases are accompanied by an emergent gauge structure.

Emergent gauge structures provide a natural framework for describing
many systems with intrinsic topological order. Of particular relevance
to the present work is the $\mathbb Z_2$ gauge structure, which appears
in several paradigmatic systems. In quantum spin liquids, an emergent
$\mathbb Z_2$ gauge structure can arise from the gauge redundancy of
parton descriptions~\cite{read1991,wen1991,senthil2000} (for a review,
see Ref.~\cite{savary2017}). A local Gauss-law constraint selects the
physical, gauge-invariant Hilbert space, while the interplay between
gauge redundancy and physical symmetries can be characterized by the
projective symmetry group~\cite{wen2002}. Kitaev's toric code provides
a canonical exactly solvable realization of $\mathbb Z_2$ topological
order~\cite{kitaev2003}. 
In Kitaev-type spin ladders, the spin degrees of freedom fractionalize
into Majorana fermions coupled to an emergent $\mathbb Z_2$ gauge
field, providing an example of fermionic fractionalization
and emergent gauge structure~\cite{kitaev2006,metavitsiadis2017}. A broader discussion of emergent gauge
theories and their associated phases can be found in
Ref.~\cite{fradkin2021}.

Gauge structures of a different form arise in fractional quantum Hall
systems, where Chern--Simons descriptions involve an emergent $U(1)$
gauge field. The temporal component of this gauge field acts as a
Lagrange multiplier imposing a local relation between gauge charge and
emergent flux~\cite{dunne1999,zhang1989}. At the mean-field level, the
statistical $U(1)$ gauge field is replaced by a self-consistent
background, with fluctuations subsequently incorporated about this
background~\cite{lopez1991,zhang1992}.
Despite their different microscopic origins and gauge structures,
these examples illustrate how emergent gauge fields and local
constraints determine the gauge-invariant physical Hilbert space.

\begin{figure}[ht]
    \centering
    \includegraphics[width=0.8\columnwidth]{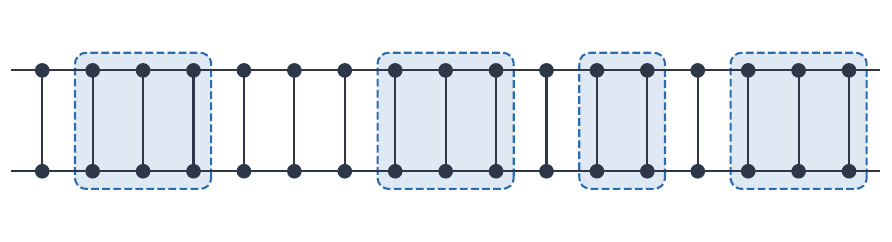}
    \caption{
Each shaded region of a disordered two-leg electron ladder contains a pair of charge-\(e/2\) semions localized on opposite legs. The shaded regions occur at random positions along the ladder. Analogous semions are localized on opposite zigzag edges of disordered graphene nanoribbons.}
    \label{fig:anyons}
\end{figure}

Two-leg electron ladders  have been investigated intensively~\cite{dagotto1996,balents1996,lin1998}.  A recent study  of disordered
two-leg electron ladders~\cite{yang2025} and zigzag graphene nanoribbons ~\cite{jeong2019,yang2020} revealed localized fractional-charge semions
and associated signatures of topological
order~\cite{yang2027}. At half filling, these semions emerge from the
interplay between disorder and electron--electron interactions and are
present in the ground state, as illustrated in
Fig.~\ref{fig:anyons}. Semions localized on opposite legs/edges of the nanostructures
form entangled pairs, and their fractionalized structure is reflected
in the entanglement spectrum~\cite{lihaldane}. The ground state also
exhibits a finite topological entanglement
entropy~\cite{levin2006,Kitaev}. Together, these properties provide
evidence for intrinsic topological order~\cite{wen1990}.

Although intrinsic topological order is often associated with an emergent gauge structure, the corresponding gauge structure in disordered two-leg electron ladders and zigzag graphene nanoribbons has so far remained unknown. A key difficulty is that these systems are microscopically distinct from quantum spin liquids and fractional quantum Hall states, so the conventional mechanisms underlying topological order in those systems do not directly apply. In particular, the emergent gauge structure does not originate from a parton construction, Kitaev's Majorana representation, a \(U(1)\) Chern--Simons field, or an underlying lattice gauge theory. Here we numerically uncover a previously unidentified emergent \(\mathbb Z_2\) gauge structure in the disordered topologically ordered phase, arising directly in the self-consistent Hartree--Fock solutions. The applicability of the Hartree--Fock approach in the regime considered here is independently supported by bosonization~\cite{yang2025} and matrix-product-state density-matrix renormalization-group (MPS-DMRG) calculations~\cite{kim2022}.

Our numerical results show that the signs of the effective bond expectation values transform as $\mathbb Z_2$ link variables, thereby revealing an emergent $\mathbb Z_2$ gauge structure. A distinctive feature is that the corresponding $\mathbb Z_2$ links can reside on effective bonds, rather than being restricted to the direct bonds of the microscopic Hamiltonian. A lattice site is denoted by the composite index
$a=(j,\ell)$, where $j$ labels the position along the ladder and
$\ell=0,1$ the leg. Within the Hartree--Fock approximation, a bond
connecting sites $a$ and $b$ is characterized by the single-particle
correlation
\begin{equation}
	\chi_{ab}
	=
	\left\langle
	\widehat c_a^\dagger \widehat c_b
	\right\rangle,
\end{equation}
where $\widehat c_b$ and $\widehat c_b^\dagger$ are the fermion
annihilation and creation operators at site $b$, respectively. Since
the Hartree--Fock bond correlations $\chi_{ab}$ considered here are
real-valued (see Sec.~20.1 of Ref.~\cite{yang2023}), we can write
\begin{equation}
	\chi_{ab}
	=
	|\chi_{ab}|u_{ab},
	\qquad
	u_{ab}
	=
	\operatorname{sgn}(\chi_{ab})
	=
	\pm1,
\end{equation}
where $|\chi_{ab}|$ is the magnitude of the bond correlation and
$u_{ab}$ denotes its sign.

A local $\mathbb Z_2$ transformation acts on the fermion operator
at site $a$ 
\begin{equation}
	\widehat c_a
	\longrightarrow
	\epsilon_a\widehat c_a,
	\qquad
	\epsilon_a=\pm1,
	\label{eq:localsign}
\end{equation}
where $\epsilon_a$ may be chosen independently at each lattice site.
Under this transformation, the bond correlation transforms as
\begin{equation}
	\chi_{ab}
	\longrightarrow
	\epsilon_a\,\chi_{ab}\,\epsilon_b.
\end{equation}
For the real-valued Hartree--Fock bond correlations considered here, the
corresponding bond sign therefore transforms as
\begin{equation}
	u_{ab}
	\longrightarrow
	\epsilon_a\,u_{ab}\,\epsilon_b.
	\label{eq:introgauge}
\end{equation}
Individual bond signs are thus gauge dependent. Products in which
each site appears an even number of times, however, are gauge
invariant because $\epsilon_a^2=1$. In particular, products around
closed contours formed by the direct bond variables define $\mathbb Z_2$
Wilson loops. More generally, the emergent gauge structures of two-leg ladders and zigzag graphene nanoribbons involve {\it effective bonds} that do not correspond to direct hopping terms in the microscopic Hamiltonian, a feature not typically present in conventional $\mathbb Z_2$ lattice gauge structures.

\begin{figure}[t]
    \centering
    \includegraphics[width=0.8\columnwidth]{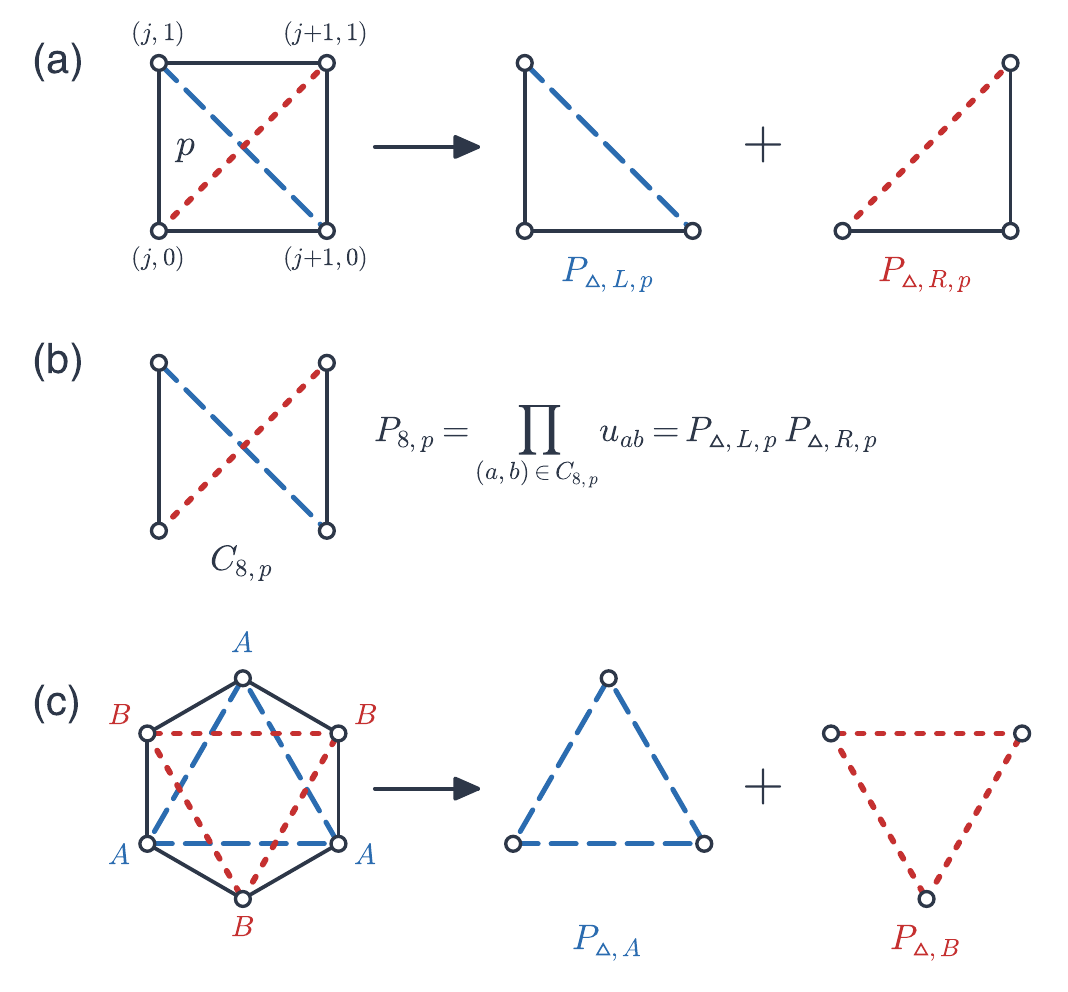}
    \caption{
    Closed contours defining the gauge-invariant bond products. Solid lines
    denote nearest-neighbor bonds, while dashed and dotted lines denote
    effective next-nearest-neighbor bonds.
    (a) Triangular contours containing one effective diagonal bond (dashed
    line). The left and right contours are denoted by $L$ and $R$,
    respectively. Note that the combined $L$ and $R$ triangular contours do
    not form an elementary plaquette of the two-leg ladder.
    (b) Figure-eight-shaped contour $C_{8,p}$ containing two effective
    diagonal bonds and two rung bonds in the two-leg ladder.
    (c) Triangular contours formed entirely from effective
    next-nearest-neighbor bonds connecting either $A$ or $B$ sublattices in
    a zigzag graphene nanoribbon.}
    \label{fig:contours}
\end{figure}

\textcolor{black}{
In the two-leg ladder, two types of gauge-invariant bond products
involving effective diagonal bonds play important roles in our
analysis: the triangular bond products $P_{\triangle,\alpha,p}$,
with $\alpha=L,R$, and the figure-eight bond product $P_{8,p}$.
The corresponding closed contours are shown in
Figs.~\ref{fig:contours}(a) and \ref{fig:contours}(b), respectively.
For each plaquette $p$, $P_{\triangle,L,p}$ and
$P_{\triangle,R,p}$ correspond to the two triangular contours formed
by an effective diagonal bond together with an adjacent rung and
longitudinal bond. The effective diagonal bonds connect
next-nearest-neighbor sites that are not directly coupled by the
microscopic hopping Hamiltonian but whose correlations arise through
indirect processes. The figure-eight product $P_{8,p}$ is instead
defined on the closed contour $C_{8,p}$ formed by the effective
diagonal bonds associated with plaquette $p$.}

The effective bond signs transform covariantly under the same local
$\mathbb Z_2$ transformation as the other bond signs. Consequently,
the local gauge factors cancel around each closed contour, so that
$P_{\triangle,\alpha,p}$ and $P_{8,p}$ are {\it gauge invariant}. These
two types of bond products play complementary roles. The figure-eight
product $P_{8,p}$ provides a direct diagnostic of the localized
fractionalized regions, whereas the triangular products
$P_{\triangle,L,p}$ and $P_{\triangle,R,p}$ serve as local
gauge-invariant building blocks for characterizing the bond
configuration. A closely related structure also appears in zigzag
graphene nanoribbons, where gauge-invariant triangular products are
formed from effective next-nearest-neighbor bonds, as illustrated in
Fig.~\ref{fig:contours}(c). These properties and their relation to
the fractionalized states are discussed in detail in the next
section.

The gauge structure identified here should be distinguished from a
fully dynamical $\mathbb Z_2$ lattice gauge theory. In the localized
Hartree--Fock regime, the bond variables $u_{ab}=\pm1$ form an
effectively frozen classical background rather than independently
fluctuating quantum gauge degrees of freedom. We therefore use the
term emergent $\mathbb Z_2$ gauge structure to describe the local
redundancy and its gauge-invariant observables. Motivated by this
structure, we later construct a candidate dynamical extension in
which the frozen bond signs are promoted to quantum link variables.
This construction should be regarded as an effective extension of
the Hartree--Fock description rather than as a microscopic derivation
of the gauge dynamics.

Distinct from this emergent $\mathbb Z_2$ gauge structure is the
physical Ising-like structure specific to the antiferromagnetic
two-leg ladder. The slowly varying staggered magnetization
$m_\ell(x)$ on leg $\ell$ develops spatial sign reversals in the
presence of disorder, producing antiferromagnetic domain walls that
occur in correlated pairs on the two legs. The resulting picture
therefore brings together three distinct but related features of the
Hartree--Fock and low-energy descriptions: a hidden $\mathbb Z_2$
gauge structure encoded in the bond signs, an Ising-like
antiferromagnetic order parameter with correlated domain walls, and
localized fractional charges bound to these domain walls.

The central microscopic result developed below is that this bond structure is not merely a formal gauge redundancy. The gauge-invariant figure-eight product directly distinguishes regions hosting localized fractional charges from their surroundings, while the triangular products provide complementary local information about the bond configuration. An analogous reorganization of the bond structure occurs in disordered zigzag graphene nanoribbons [see Fig.~\ref{fig:contours}(c)]. These microscopic Hartree--Fock results motivate the candidate dynamical theory introduced later, which is intended only as a possible low-energy extension beyond the frozen-link description. More broadly, the emergence of a $\mathbb Z_2$ gauge structure despite their microscopic differences suggests a previously unrecognized connection between disordered two-leg electron ladders and quantum spin liquids.

The remainder of this paper is organized as follows.
Section~\ref{Wilson} introduces the local $\mathbb Z_2$ transformation and the
associated gauge-invariant bond products.  Section~\ref{Z2gauge} examines their
relation to localized fractional charges in the Hartree--Fock
solutions. Section~\ref{DM} develops the effective low-energy description. Section~\ref{candidate} constructs a phenomenological dynamical $\mathbb Z_2$ lattice
gauge theory.
  Section~\ref{Diff} contrasts this structure with that of a conventional $\mathbb Z_2$ quantum spin liquid, and Sec.~\ref{Conclu}
summarizes the main results.

\section{\texorpdfstring{$\mathbb{Z}_2$}{Z2} Transformation and Gauge-Invariant Bond Products}
\label{Wilson}

We now introduce the gauge-invariant bond products used to characterize
the sign structure of the Hartree--Fock bond correlations.
As defined in the Introduction, a bond connecting sites $a$ and $b$
is characterized by the single-particle correlation $\chi_{ab}$,
with $u_{ab}=\operatorname{sgn}(\chi_{ab})=\pm1$ denoting its sign.
Importantly, such a bond need not correspond to a direct hopping term
in the microscopic Hamiltonian. In particular, $\chi_{ab}$ may be
nonzero between next-nearest-neighbor sites even when the microscopic
Hamiltonian contains only nearest-neighbor hopping. We refer to such
correlations as \emph{effective  bonds}; depending on the separation
between the sites, they may be next-nearest-neighbor or further-neighbor
bonds.

Although an individual bond sign $u_{ab}$ is gauge dependent, products
of bond signs around closed contours are gauge invariant. For a closed
contour $C$ formed by the bond variables, we define
\begin{equation}
	W_C
	=
	\prod_{(a, b)\in C}u_{ab}.
	\label{eq:WilsonLoop}
\end{equation}
Under a local $\mathbb Z_2$ transformation, each site on the contour
appears twice, so that the corresponding factors of $\epsilon_a$
cancel. Consequently,
\begin{equation}
	W_C=\pm1
\end{equation}
is gauge invariant and has the algebraic form of a
$\mathbb Z_2$ Wilson loop~\cite{wegner1971,kogut1979}.  In the frozen Hartree--Fock
description, it characterizes the gauge-invariant sign structure
associated with the closed contour $C$.

Of particular interest are closed contours in the two-leg ladder that
involve effective diagonal bonds and define gauge-invariant bond
products. An effective  diagonal bond connecting next-nearest-neighbor sites,
together with an adjacent rung bond and a longitudinal bond, forms a
closed triangular contour. The corresponding left and right
triangular bond products for plaquette $p$ are
[see Fig.~\ref{fig:contours}(a)]
\begin{align}
P_{\triangle,L,p} &=
  \underbrace{u_{(j,1),(j,0)}}_{u_{\mathrm{rung},j}}\,
  \underbrace{u_{(j,0),(j+1,0)}}_{u_{\mathrm{leg}}}\,
  \underbrace{u_{(j+1,0),(j,1)}}_{u_{\mathrm{diag},L}},
  \\[4pt]
P_{\triangle,R,p} &=
  \underbrace{u_{(j+1,1),(j+1,0)}}_{u_{\mathrm{rung},j+1}}\,
  \underbrace{u_{(j+1,0),(j,0)}}_{u_{\mathrm{leg}}}\,
  \underbrace{u_{(j,0),(j+1,1)}}_{u_{\mathrm{diag},R}} .
\end{align}
Although the effective  diagonal bonds do not correspond to direct
hopping links of the microscopic ladder, their signs transform
according to Eq.~\eqref{eq:introgauge}. Since each site on a
triangular contour appears in exactly two bond factors, the local
$\mathbb Z_2$ factors cancel pairwise. Consequently,
$P_{\triangle,L,p}$ and $P_{\triangle,R,p}$ are individually
gauge invariant and take values $\pm1$.

The triangular bond products therefore provide local gauge-invariant
characterizations of the bond-sign configuration. We denote the two
triangular products by $P_{\triangle,\alpha,p}$, with
$\alpha=L,R$. If the effective diagonal bond of a given triangular
contour reverses sign while the rung and longitudinal bond signs remain
unchanged, the corresponding triangular product changes sign,
\begin{equation}
	P_{\triangle,\alpha,p}
	\longrightarrow
	-P_{\triangle,\alpha,p}.
\end{equation}
Thus, changes in the effective diagonal bond-sign pattern are directly
encoded in the local gauge-invariant quantities
$P_{\triangle,\alpha,p}$. The larger figure-eight bond product will be
introduced separately in the next section.

\section{Hidden \texorpdfstring{$\mathbb{Z}_2$}{Z2} Gauge Structure and Fractionalization}
\label{Z2gauge}

\begin{figure}[tb]
	\centering
	\includegraphics[width=0.9\linewidth]{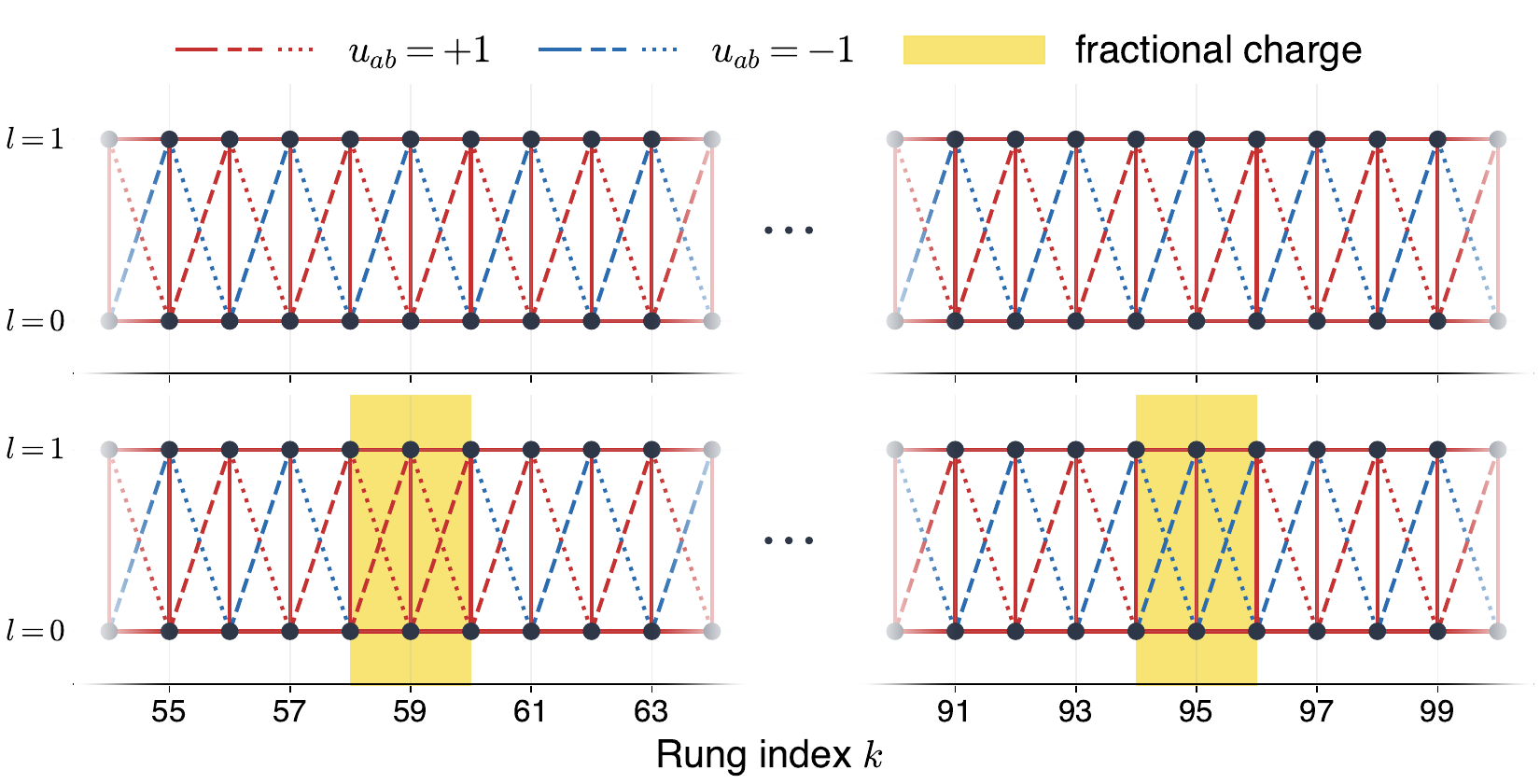}
	\caption{Schematic illustration of the bond signs $u_{ab}$ in a two-leg
electron ladder with nearest-neighbor hopping. The upper panels show
the bond configurations in the absence of disorder, while the lower
panels show the corresponding configurations in the presence of
disorder. In the disordered case, two pairs of fractional charges are
localized at different positions along the ladder. Positive and
negative values of $u_{ab}$ are indicated by red and blue,
respectively, while regions containing pairs of fractional charges are
highlighted by yellow boxes. Within each yellow box, the diagonal
bonds have the same sign and are therefore shown in the same color.
These diagonal bonds do not represent direct hopping terms in the
microscopic Hamiltonian; rather, they characterize effective
correlations between sites coupled indirectly through
nearest-neighbor hopping processes.}
	\label{fig:placeholder1}
\end{figure}

We now apply the preceding construction to the self-consistent
Hartree--Fock solutions in the intrinsic topological phase of the
disordered two-leg ladder~\cite{yang2025}. We focus primarily on the
two-leg ladder because its simple geometry makes the emergent
$\mathbb Z_2$ gauge structure and the corresponding gauge-invariant
bond products particularly transparent. For comparison, we also
present results for disordered zigzag graphene nanoribbons, which
exhibit a closely related structure.

Because the Hartree--Fock equations admit several competing
self-consistent solutions, the choice of initial state is important.
We initialize the calculation with a nearly paramagnetic state
containing a small spin splitting. The resulting self-consistent
solutions are consistent with the corresponding density-matrix
renormalization-group results~\cite{kim2022} and with the
bosonization analysis~\cite{yang2025}, providing independent support
for this choice of initial condition.

The fractionalized phase occurs at intermediate disorder, where the
relevant electronic states are localized while a finite spectral gap
is maintained. Localization suppresses the spatial overlap of the
electronic wave functions, while the finite gap suppresses low-energy
excitations. These features limit the fluctuations that would
otherwise strongly mix competing local configurations and help
explain why the Hartree--Fock approximation provides a reasonable
description of the local charge, spin, and bond structure in this
regime.

We now examine, within the Hartree--Fock approximation, the correlation
between the bond-sign structure and the localized fractional charges.
As shown in Fig.~\ref{fig:placeholder1}, within each yellow region
containing a pair of fractional charges, the two effective  diagonal bonds
of each plaquette have the same sign, although their common sign may be
either positive or negative.

To characterize this bond structure in a gauge-invariant manner, we
consider the figure-eight contour $C_{8,p}$ shown in
Fig.~\ref{fig:contours}(b), which involves the effective  diagonal bonds
associated with plaquette $p$. We define the corresponding bond product
as
\begin{equation}
\begin{aligned}
	P_{8,p} &= \prod_{(a, b)\in C_{8,p}} u_{ab} \\
    &= u_{(j,0),(j,1)}\, u_{(j,1),(j+1,0)}\, u_{(j+1,0),(j+1,1)}\, u_{(j+1,1),(j,0)}.
\end{aligned}
	\label{eq:figureeight}
\end{equation}
Because each site on the figure-eight contour appears an even number
of times, the local $\mathbb Z_2$ factors cancel, and $P_{8,p}$ is
gauge invariant. The Hartree--Fock solutions yield
\begin{equation}
	P_{8,p}
	=
	\begin{cases}
		+1, & \text{inside a fractionalized region},\\
		-1, & \text{outside a fractionalized region}.
	\end{cases}
	\label{eq:figureeight_sign}
\end{equation}
Equation~(\ref{eq:figureeight_sign}) is a central result of this
work: the figure-eight bond product provides a direct gauge-invariant
diagnostic of the fractionalized regions. Thus, the emergent
$\mathbb Z_2$ structure is tied to a spatially resolved property of the
fractionalized Hartree--Fock ground state rather than being only a
formal rewriting of individual bond signs.

Outside these regions, the two effective  diagonal bonds associated with
each plaquette have opposite signs, whereas the nearest-neighbor bond
signs remain unchanged at $+1$ throughout the system. The localized
fractional charges are therefore correlated with a sign reversal of
the gauge-invariant figure-eight bond product and a characteristic
reorganization of the effective  diagonal bond-sign structure, while the
nearest-neighbor bond-sign structure remains unchanged.

A closely related structure arises in {\it zigzag graphene
nanoribbons}, where triangular contours can be formed entirely from
effective next-nearest-neighbor (NNN) bonds connecting sites within
the same sublattice, as illustrated in Fig.~\ref{fig:contours}(c).
We define the corresponding triangular bond products by
\begin{equation}
P_{\triangle,\mu}
=
\prod_{q\in\partial\triangle_\mu}
u_q^{\rm NNN},
\qquad
\mu=A,B,
\label{eq:ZGNRtriangularProducts}
\end{equation}
where $\partial\triangle_\mu$ denotes the triangular contour formed
by three effective NNN bonds connecting sites of sublattice $\mu$,
and $u_q^{\rm NNN}=\pm1$ denotes the sign of each of these three
effective NNN bonds.
 Thus, $P_{\triangle,A}$ and $P_{\triangle,B}$ denote the
gauge-invariant triangular products associated with the $A$ and $B$
sublattices, respectively.

\begin{figure}
	\centering
	\includegraphics[width=0.8\columnwidth]{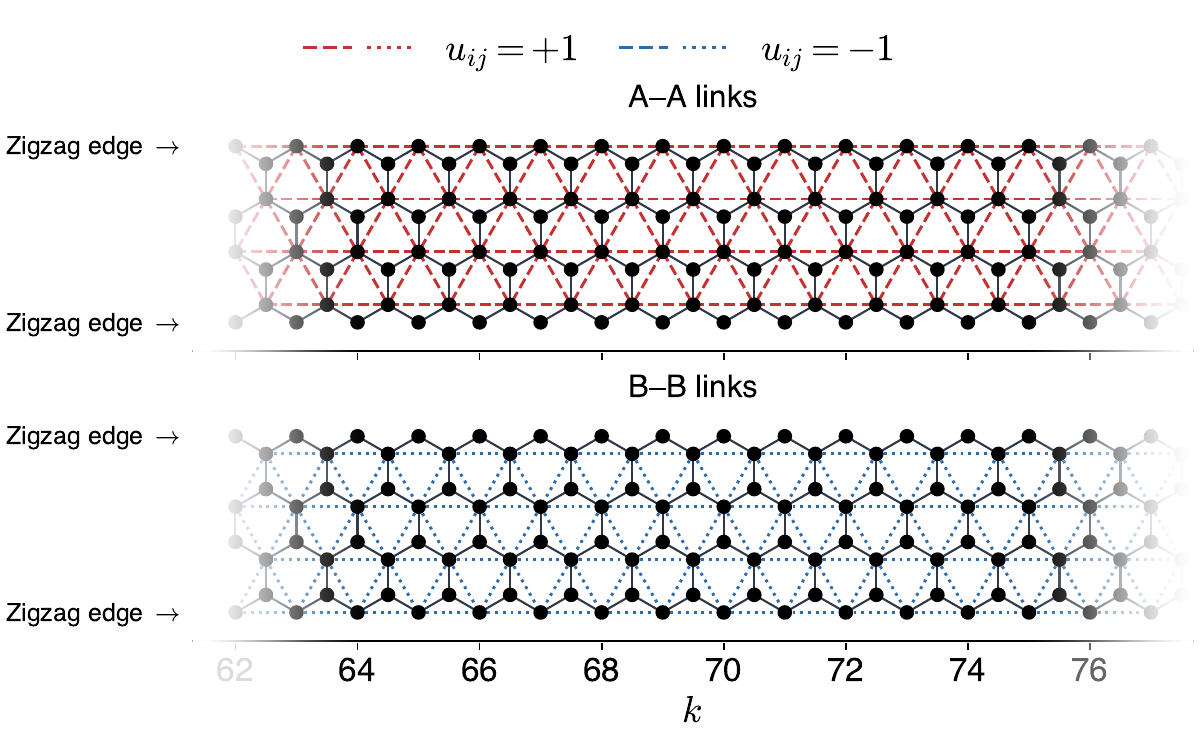}
	\caption{Numerical results for the next-nearest-neighbor bond signs of a zigzag
graphene nanoribbon in the {\it absence of disorder}, in the
{\it symmetry-protected phase}. The honeycomb lattice consists of two
interpenetrating triangular sublattices, conventionally denoted by
$A$ and $B$, which are shown separately in the upper and lower panels,
respectively. The primitive unit cell contains one site from each
sublattice, while the characteristic six-site loops form hexagonal
plaquettes, indicated by thin gray lines. The next-nearest-neighbor
$A$--$A$ bonds are shown in the upper panel and the corresponding
$B$--$B$ bonds in the lower panel. The index $k$ labels the site
positions along the zigzag direction.
 }
	\label{fig:zgnr}
\end{figure}

\begin{figure}
    \centering
    \includegraphics[width=0.8\columnwidth]{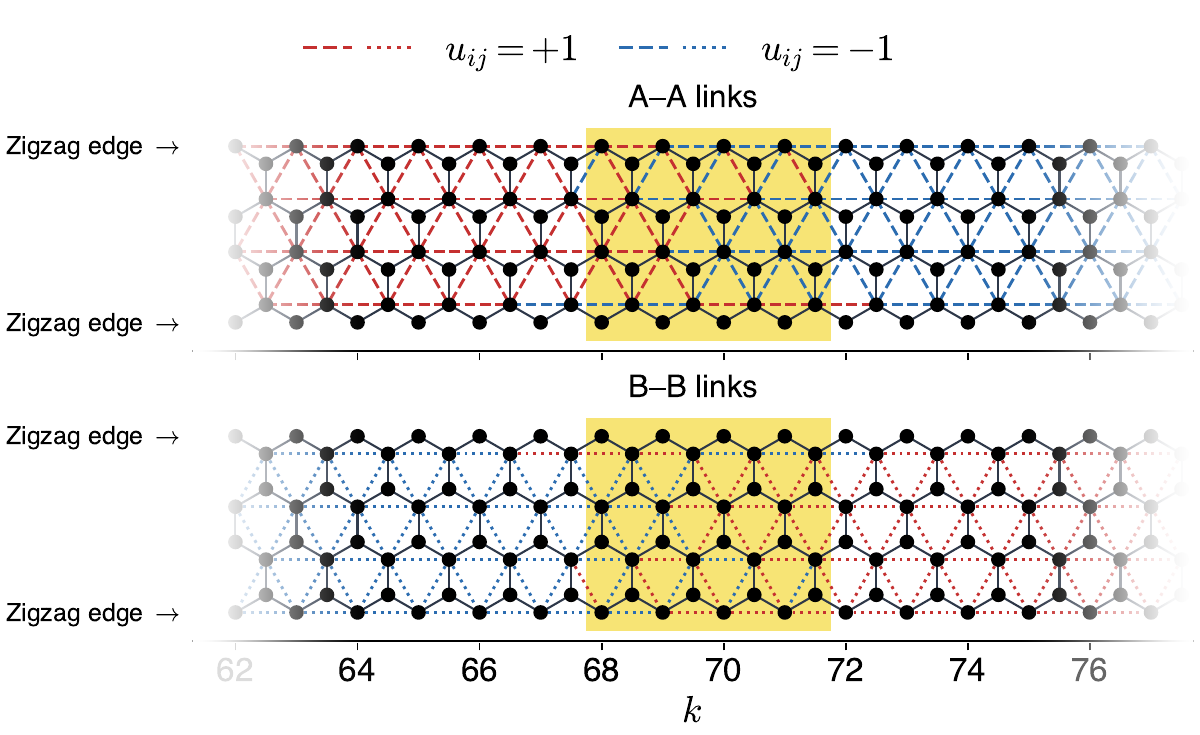}
    \caption{Same as Fig.~\ref{fig:zgnr}, but in the presence of disorder. Numerical
results are shown for the next-nearest-neighbor bond signs of a zigzag
graphene nanoribbon in the topologically ordered phase. A pair of
fractional charges is localized on opposite zigzag edges near
$k\approx70$, as highlighted by the yellow box. The triangular
bond-product signs change across the region containing the localized
fractional charges, revealing a corresponding change in the local
gauge-invariant bond configuration.
}
    \label{fig:placeholder2}
\end{figure}

\textcolor{black}{In the absence of disorder (Fig.~\ref{fig:zgnr}), the effective NNN
bond signs repeat periodically along the zigzag direction, so that
$P_{\triangle,A}$ and $P_{\triangle,B}$ remain uniform along the
ribbon. In the disordered, topologically ordered regime
(Fig.~\ref{fig:placeholder2}), however, this uniform pattern is
interrupted within the region containing a pair of fractional charges
localized on opposite zigzag edges. Specifically, with increasing
$k$, $P_{\triangle,A}$ changes from $+1$ to $-1$, whereas
$P_{\triangle,B}$ changes from $-1$ to $+1$. In contrast, the signs
of the nearest-neighbor and effective third-nearest-neighbor bonds
remain unchanged at $+1$ and $-1$, respectively. The fractionalized
region is therefore accompanied specifically by sign reversals of the
two triangular products constructed from the effective NNN bonds.
The two fractional charges localized on opposite edges are mutually
entangled within the region highlighted in
yellow~\cite{le2026}.}

The microscopic origin of this correlation remains to be clarified.
In particular, deriving the effective diagonal-link dynamics from the
disordered two-leg Hubbard model would help explain why the formation
of localized fractional charges is accompanied by the observed
reorganization of the gauge-invariant bond structure. This question
provides additional motivation for the candidate dynamical extension
constructed in Sec.~\ref{candidate}.

\pagebreak

\section{Mean-Field Hamiltonian for a Disordered Single Leg}
\label{DM}

Before constructing the gauge-invariant dynamical theory for the
two-leg electron ladder, we formulate the mean-field Hamiltonian in
a fixed gauge using a second-quantized description of the fermionic
degrees of freedom. In this description, the bond-sign variables take
definite values and local gauge invariance is not manifest, whereas
gauge-invariant quantities such as closed-contour bond products remain
unchanged.

We now derive the single-leg contribution starting from the mean-field
Hubbard model. Although this derivation is standard, we present it
explicitly because it provides an important microscopic starting point
for constructing the dynamical $\mathbb Z_2$ gauge theory developed
below. For a single leg, the mean-field Hamiltonian consists of the
nearest-neighbor hopping term, the antiferromagnetic contribution
obtained from the mean-field decoupling of the on-site Hubbard
interaction, and the disorder potential,
\begin{equation}
	\widehat{H}_{\rm MF}
	=
	\widehat{H}_{\rm hop}
	+
	\widehat{H}_{U}^{\rm MF}
	+
	\widehat{H}_{\rm dis}.
\end{equation}

We consider these contributions in turn.

\emph{Hopping term.---}
The hopping term is
\begin{equation}
	\widehat{H}_{\rm hop}
	=
	-t\sum_{j,\sigma}
	\left(
	\widehat{c}_{j\sigma}^\dagger
	\widehat{c}_{j+1,\sigma}
	+\mathrm{h.c.}
	\right),
	\label{H_hop0}
\end{equation}
where $\sigma= \uparrow,\downarrow$ is a spin index.

\emph{On-site repulsion.---}
Within a mean-field treatment of the on-site Hubbard interaction
\cite{yang2025},
\begin{equation}
	\widehat{H}_U
	=
	U \sum_j \widehat{n}_{j\uparrow} \widehat{n}_{j\downarrow},
\end{equation}
we use the collinear Hartree--Fock decoupling
\begin{equation}
	\widehat{n}_{j\uparrow} \widehat{n}_{j\downarrow}
	\simeq
	\langle \widehat{n}_{j\downarrow}\rangle \widehat{n}_{j\uparrow}
	+
	\langle \widehat{n}_{j\uparrow}\rangle \widehat{n}_{j\downarrow}
	-
	\langle \widehat{n}_{j\uparrow}\rangle
	\langle \widehat{n}_{j\downarrow}\rangle .
\end{equation}
Introducing the local charge density and spin polarization expectation values
at site $j$,
\begin{equation}
	\langle \widehat{n}_j \rangle
	=
	\langle \widehat{n}_{j\uparrow} + \widehat{n}_{j\downarrow}\rangle,
	\quad
	\langle \widehat{S}_j^z \rangle
	=
	\frac{1}{2}
	\langle \widehat{n}_{j\uparrow} - \widehat{n}_{j\downarrow}\rangle,
\end{equation}
we have
\begin{equation}
	\langle \widehat{n}_{j\uparrow}\rangle
	=
	\frac{\langle \widehat{n}_j \rangle }{2}+\langle \widehat{S}_j^z \rangle,
	\quad
	\langle \widehat{n}_{j\downarrow}\rangle
	=
	\frac{\langle \widehat{n}_j \rangle}{2}- \langle \widehat{S}_j^z \rangle.
\end{equation}
The mean-field Hubbard term therefore becomes
\begin{align}
\label{meanfieldU}
	\widehat{H}_U^{\rm MF}
	=&
	\frac{U}{2}\sum_j \langle \widehat{n}_j \rangle
	\left(
	\widehat{n}_{j\uparrow} + \widehat{n}_{j\downarrow}
	\right)
	\nonumber -
	U\sum_j \langle \widehat{S}_j^z \rangle
	\left(
	\widehat{n}_{j\uparrow}-\widehat{n}_{j\downarrow}
	\right)
	\nonumber\\
	&+
	U\sum_j
	\left[
	\langle \widehat{S}_j^z \rangle^2-\frac{\langle \widehat{n}_j \rangle^2}{4}
	\right].
\end{align}

Antiferromagnetic order is characterized by the staggered spin
polarization
\begin{equation}
	\langle \widehat{S}_j^z \rangle
	=
	\frac{1}{2}
	\left\langle
	\widehat{n}_{j\uparrow}- \widehat{n}_{j\downarrow}
	\right\rangle
	=
	(-1)^j\Delta_j,
	\label{spin}
\end{equation}
where $\Delta_j$ is the slowly varying and signed antiferromagnetic order
parameter. The two signs of $\Delta_j$ correspond to the two possible
orientations of the N\'{e}el order, with a sign reversal defining an
antiferromagnetic domain wall.

\textcolor{black}{We define the corresponding self-consistent antiferromagnetic
mean-field mass as
\begin{equation}
	m(x_j)=U\Delta_j,
	\label{meanfieldmass}
\end{equation}
where $U$ is the on-site Hubbard interaction. In the low-energy
Dirac description, $m(x_j)$ plays the role of the position-dependent
Dirac mass. Within an antiferromagnetic domain, $m(x_j)$ maintains a
uniform sign, while a sign reversal defines a mass kink. Such a kink
can bind a localized midgap state through the Jackiw--Rebbi
mechanism~\cite{jackiw1976}, closely related to the soliton bound to
a dimerization domain wall in polyacetylene~\cite{heeger1988}. In the
present system, disorder induces spatial variations of the
antiferromagnetic Dirac mass and can generate localized magnetic
kinks at random positions along the ladder. More generally, impurity
effects in interacting one-dimensional systems have been extensively
studied~\cite{Kane1992,Furusaki1993}.}

  The mean-field decoupling produces the additional energy
\begin{equation}
	E_{\rm AF}^{(0)}
	=
	\sum_j\frac{m_j^2}{U},
\end{equation}
apart from an irrelevant density-dependent constant. Since this term
contains no fermionic operators, it does not affect the single-particle
spectrum and will be omitted below.


\emph{Disorder term.---}
At half filling, the spatially uniform part of the Hartree term can
be absorbed into the chemical potential, whereas its spatially
varying part must be retained. 
Writing
$\langle\widehat n_j\rangle=\bar n+\delta n_j$, with $\bar n=1$ at
half filling, we define the self-consistent effective site potential,
\begin{equation}
V_j^{\rm eff}
=
V_j
+
\frac{U}{2}
\left(
\langle \widehat n_j\rangle-\bar n
\right).
\label{eq:Veff}
\end{equation}
showing explicitly that the effective potential contains both the bare disorder potential $V_j$ and the self-consistent Hartree correction arising from local density fluctuations. The disorder term in the Hartree--Fock Hamiltonian can therefore be
written as
\begin{equation}
\widehat H_{\rm dis}
=
\sum_{j,\sigma}
V_j^{\rm eff}
\widehat c_{j\sigma}^{\dagger}
\widehat c_{j\sigma}.
\label{eq:HD}
\end{equation}
Thus, the bare disorder potential \(V_j\) is renormalized
self-consistently by the spatial variation of the local Hartree
density.


\section{A Phenomenological Discrete
\texorpdfstring{$\mathbb{Z}_2$}{Z2}
Gauge Theory for the Two-Leg Ladder}
\label{candidate}

In the previous section, we considered the Hartree--Fock Hamiltonian
of a single leg and its low-energy Dirac description. We now turn to
the full two-leg ladder and propose a minimal candidate quantum
lattice gauge theory with local $\mathbb Z_2$ gauge
symmetry~\cite{montvay1994,kogut1975}, motivated by the emergent gauge
structure identified in the Hartree--Fock solutions. By promoting the
frozen Hartree--Fock link variables to dynamical quantum degrees of
freedom, this effective theory provides a framework for incorporating
gauge-field fluctuations beyond the Hartree--Fock approximation,
particularly near gap closing, where such fluctuations are expected
to become increasingly important.

To formulate this gauge structure on the ladder, we first identify the
bonds on which the $\mathbb Z_2$ link variables reside. The microscopic
ladder contains longitudinal bonds connecting neighboring sites along
each leg and transverse rung bonds connecting the two legs. At the
Hartree--Fock level, the signs of the corresponding bond variables
behave as effectively frozen $\mathbb Z_2$ link variables, while
gauge-invariant products of these bond signs characterize the bond
reorganization associated with the fractionalized states.

To incorporate quantum fluctuations beyond the frozen-link
Hartree--Fock description, we promote the relevant bond signs to
dynamical $\mathbb Z_2$ link variables represented by the Pauli
operators $\widehat{\tau}_{ab}^{z}$ and
$\widehat{\tau}_{ab}^{x}$. Here $a$ and $b$ denote the endpoints of
a dynamical link and may therefore lie on the same or opposite legs.
The eigenvalues $\tau_{ab}^{z}=\pm1$ of
$\widehat{\tau}_{ab}^{z}$ represent the two possible signs of the
corresponding bond variable. In addition to the longitudinal and rung
links associated with the microscopic ladder bonds, we introduce
effective diagonal links associated with the diagonal-bond structure
identified in the Hartree--Fock solutions.

We seek an effective description that captures the essential
low-energy $\mathbb Z_2$ gauge dynamics suggested by the microscopic
system. The resulting Hamiltonian should therefore be regarded as a
phenomenological low-energy effective theory rather than as a gauge theory
derived directly from the original Hubbard model. In constructing
this theory, we promote the effective diagonal-bond signs identified
in the Hartree--Fock analysis to dynamical two-state variables. This
constitutes a phenomenological assumption whose validity, together
with that of the proposed effective theory, must ultimately be tested
against the microscopic model.

\subsection{Proposed \texorpdfstring{$\mathbb{Z}_2$}{Z2} Gauge-Invariant Hamiltonian}

The proposed gauge-invariant effective Hamiltonian is
\begin{equation}
	\widehat H_{\rm eff}
	=
	\widehat H_{\rm m}
	+
	\widehat H_{\rm diag}
	+
	\widehat H_{\rm conv}.
	\label{eq:Heff}
\end{equation}
We discuss the physical content of each contribution in turn.

\emph{Matter Hamiltonian.---} The matter Hamiltonian decomposes into the two spin sectors,
\begin{equation}
	\widehat H_{\rm m}
	=
	\widehat H_{\rm m}^{\uparrow}
	+
	\widehat H_{\rm m}^{\downarrow}.
\end{equation}
 For each spin sector, a gauge-covariant matter Hamiltonian may be
written as
\begin{equation}
\widehat H_{\rm m}^\sigma
=
-\sum_{\langle ab\rangle}
t_{ab}
\left(
\widehat c_{a\sigma}^{\dagger}
\widehat\tau_{ab}^{\,z}
\widehat c_{b\sigma}
+\mathrm{h.c.}
\right)
+
\widehat H_{\rm AF}^{\sigma}
+
\widehat H_{\rm dis}^{\sigma}.
	\label{eq:Hmatter}
\end{equation}
Here, $t_{ab}$ denotes the microscopic hopping amplitude on the
ordinary longitudinal and rung bonds; it does not include the
effective diagonal links introduced below.
 The term
$\widehat H_{\rm dis}^{\sigma}$ denotes the disorder contribution,
including any disorder-induced interleg coupling and the spatially
varying mean-field Hartree contribution arising from the on-site
Hubbard interaction $U$ [see Eq.~\eqref{eq:HD}].

\textcolor{black}{The spin-dependent part of the mean-field
Hubbard term $\widehat H_U^{\rm MF}$, is given by
\begin{equation}
	\widehat H_{\rm AF}^{\sigma}
	=
	-s_\sigma U
	\sum_{j,\ell}
	(-1)^j\Delta_{j\ell}\,
	\widehat n_{j\ell\sigma},
	\quad
	s_\sigma=
	\begin{cases}
		+1, & \sigma=\uparrow\\
		-1, & \sigma=\downarrow
	\end{cases}
	\label{eq:HAF}
\end{equation}}
where $\Delta_{j\ell}$ is the local staggered magnetization amplitude,
which defines the position-dependent antiferromagnetic Dirac mass on
leg $\ell$ through
\begin{equation}
	m_\ell(x_j)
	=
	U\Delta_{j\ell}.
\end{equation}
Because of the spin-dependent factor $s_\sigma$, the two spin sectors
experience Dirac masses of opposite sign on the same leg, reflecting
the local antiferromagnetic order.
The effective disorder potential and the $\mathbb Z_2$ link variables,
by contrast, are common to both spin sectors.

Numerical results for the disordered two-leg ladder~\cite{yang2025} further show that
the antiferromagnetic masses on the two legs are approximately locked
with opposite signs at corresponding lattice sites,
\begin{equation}
	m_1(x_j)\simeq -m_2(x_j).
\label{eq:AFmasslocking}
\end{equation}
Consequently, a sign reversal of the antiferromagnetic mass occurs as
a correlated pair of magnetic kinks on the two legs.
 These correlated
domain-wall configurations accompany the instanton processes in the
interacting charge sector that generate the localized fractional
charges.


\emph{Electric-Field and Plaquette-Flux Terms.---}  We now consider the standard $\mathbb Z_2$ gauge-field contribution,
$\widehat H_{\rm conv}$, which is closely related to the conventional
$\mathbb Z_2$ lattice gauge theory introduced by Wegner and subsequently
developed in the lattice-gauge framework of Kogut and
Susskind~\cite{wegner1971,kogut1975}. Related $\mathbb Z_2$ gauge
theories have been applied to fractionalization in strongly correlated
electron systems~\cite{senthil2000} and to quantum spin liquids and
resonating-valence-bond states~\cite{read1991,wen1991,moessner2001,
moessner2002,balents2002}.

For the ordinary longitudinal and rung links of the ladder, we take
\begin{equation}
	\widehat H_{\rm conv}
	=
	-h\sum_q\widehat{\tau}_{q}^{\,x}
	-K_{\square}\sum_p\widehat B_p,
	\label{eq:latticeZ2}
\end{equation}
where $q\equiv(a,b)$ labels an ordinary link connecting sites $a$ and
$b$, and $p$ labels an elementary rectangular plaquette. The effective diagonal links are excluded from the sums in
Eq.~\eqref{eq:latticeZ2}; their quantum dynamics and the associated
triangular bond-product terms are instead incorporated separately in
$\widehat H_{\rm diag}$. The terms proportional to $h$ and $K_{\square}$ have the standard
electric-field and plaquette-flux forms, respectively, of a
$\mathbb Z_2$ lattice gauge theory.

The plaquette operator is defined by
\begin{equation}
	\widehat B_p
	=
	\prod_{q\in\partial p}
	\widehat{\tau}_{q}^{\,z},
	\label{eq:latticeFluxProducts}
\end{equation}
where $\partial p$ denotes the four ordinary longitudinal and rung
links forming the boundary of plaquette $p$.
The operator $\widehat B_p$ is the Wilson-loop operator around an
elementary plaquette and measures the corresponding gauge-invariant
$\mathbb Z_2$ flux. Since $\widehat B_p$ is diagonal in the
$\tau^z$ basis, this term does not itself generate link flips.
Instead, $K_{\square}$ controls the energetic cost of different
local $\mathbb Z_2$ flux configurations.

For a periodic ladder, the plaquette-flux operators obey the global
relation
\begin{equation}
\prod_p\widehat{B}_p
=
\widehat{W}_{\rm leg_0}
\widehat{W}_{\rm leg_1},
\label{eq:globalWilsonRelation}
\end{equation}
because the rung-link operators cancel pairwise in the product over
all plaquettes. This identity remains valid in the presence of
disorder, although the individual plaquette-flux eigenvalues may vary
spatially.

In the $\widehat{\tau}^{\,z}_q$ eigenbasis,
$\widehat{\tau}^{\,x}_q$ flips the corresponding link variable,
\begin{equation}
\tau^z_q=+1
\quad\longleftrightarrow\quad
\tau^z_q=-1.
\end{equation}
Thus, the coefficient $h$ controls quantum fluctuations of the
ordinary $\mathbb Z_2$ gauge links and plays the role of an
electric-field coupling.

\emph{Effective-Link and Triangular-Product Terms in
$\widehat H_{\rm diag}$.---}
As discussed above, the conventional $\mathbb Z_2$ gauge Hamiltonian
$\widehat H_{\rm conv}$ includes only longitudinal and rung links,
with plaquette-flux terms defined on the elementary plaquettes
of the ladder. Such a theory, however, does
not contain the diagonal links required to represent the triangular
gauge-invariant products identified in the Hartree--Fock solutions.
To incorporate these local triangular contours into the effective
theory, we therefore introduce effective diagonal links and the
corresponding triangular-product terms. We further promote the
diagonal-link signs to dynamical two-state variables. 
The phenomenological contribution associated with the effective
diagonal links and the corresponding triangular bond products is
taken to be
\begin{equation}
\widehat H_{\rm diag}
=
-h_d\sum_d\widehat\tau_d^x
-K_\triangle\sum_p\sum_{\alpha=L,R}
\widehat P_{\triangle,\alpha,p}.
\label{eq:Htri}
\end{equation}
Here $d$ runs over the effective diagonal links, while
$\alpha=L,R$ labels the two triangular contours retained for each
plaquette $p$, as shown in Fig.~\ref{fig:contours}(a).
\textcolor{black}{The two triangular bond-product operators associated with plaquette
$p$, each containing one effective diagonal link, are defined by
\begin{align}
\widehat P_{\triangle,\alpha,p}
&=
\prod_{q\in\partial\triangle_{\alpha,p}}
\widehat\tau_q^z,
\qquad
\alpha=L,R,
\\
\widehat P_{\triangle,L,p}
&=
\widehat\tau^z_{{\rm rung},j}\,
\widehat\tau^z_{{\rm leg},p}\,
\widehat\tau^z_{{\rm diag},L,p},
\\
\widehat P_{\triangle,R,p}
&=
\widehat\tau^z_{{\rm rung},j+1}\,
\widehat\tau^z_{{\rm leg},p}\,
\widehat\tau^z_{{\rm diag},R,p},
\label{eq:triangularProduct}
\end{align}
where $\partial\triangle_{\alpha,p}$ denotes the three-link boundary
of the corresponding triangular contour. Now all these three quantities are elevated to operator as compared 
to the previous $u_{ab}$ descriptions.
The coefficient $K_\triangle$ controls the energetic preference
between the two eigenvalues $P_{\triangle,\alpha,p}=\pm1$ and
therefore favors particular local gauge-invariant bond
configurations. Both $K_\triangle$ and $h_d$ are phenomenological parameters of the
candidate low-energy effective theory.}

The first term in Eq.~(\ref{eq:Htri}) introduces quantum fluctuations of the
effective diagonal-link variables. Each rectangular plaquette
admits two geometrically distinct effective diagonal links. Since
\begin{equation}
\widehat\tau_d^x\widehat\tau_d^z\widehat\tau_d^x
=
-\widehat\tau_d^z,
\end{equation}
the operator $\widehat\tau_d^x$ reverses the corresponding
$\widehat\tau_d^z$ eigenvalue,
\begin{equation}
\tau_d^z=+1
\quad\longleftrightarrow\quad
\tau_d^z=-1.
\end{equation}
Thus, $h_d$ controls quantum fluctuations of the effective
diagonal-link variables.

The second term in $\widehat H_{\rm diag}$ is constructed from
gauge-invariant triangular bond-product operators involving the
effective diagonal links. Under the local transformation
\begin{equation}
\widehat{\tau}_{ab}^{z}
\longrightarrow
\epsilon_a\widehat{\tau}_{ab}^{z}\epsilon_b,
\qquad
\epsilon_a,\epsilon_b=\pm1,
\end{equation}
each vertex of the triangular contour occurs in two link factors, so
the local gauge factors cancel pairwise.  Consequently,
$\widehat P_{\triangle,\alpha,p}$ is gauge invariant and has
eigenvalues $\pm1$.

In the effective theory, we retain two selected contours,
one associated with each effective diagonal [see Fig.~\ref{fig:contours}(a)]. This
choice is a phenomenological truncation and does not follow from an
algebraic relation among the four geometrically possible triangular
products.

\emph{The Hartree--Fock Frozen-Link Limit.---}
\textcolor{black}{Finally, the connection to the Hartree--Fock description becomes
explicit in the frozen-link limit. When the link variables are fixed
at their Hartree--Fock values, quantum transitions between different
link configurations are excluded. We therefore take
\begin{equation}
    h=h_d=0,
    \qquad
    \widehat{\tau}_{ab}^{z}
    \longrightarrow
    u_{ab}=\pm1.
\end{equation}
The plaquette and triangular terms then contribute fixed energies
for the chosen bond configuration, which can be absorbed into the
reference energy. Thus, the Hartree--Fock results are recovered in the
frozen-link limit of the proposed phenomenological theory.}

The terms $\widehat H_{\rm diag}$ and $\widehat H_{\rm conv}$ may
become particularly important as the gap approaches zero, a regime in
which quantum fluctuations are enhanced and the Hartree--Fock
approximation is expected to become less reliable.

\subsection{Gauge Invariance}

Promoting the Hartree--Fock bond signs to quantum link variables
introduces an enlarged, gauge-redundant Hilbert space. In the
candidate dynamical theory, we therefore identify the physical
subspace by imposing a local Gauss-law constraint. Each dynamical
link $\lambda$ carries Pauli operators
$\widehat{\tau}^{\,z}_\lambda$ and
$\widehat{\tau}^{\,x}_\lambda$, and a natural local gauge generator
at site $a$ is
\begin{equation}
	\widehat G_a
	=
	(-1)^{\widehat n_a}
	\prod_{\lambda\ni a}
	\widehat{\tau}^{\,x}_{\lambda},
	\label{eq:GaussGenerator}
\end{equation}
where $\lambda\ni a$ denotes all dynamical links incident on site
$a$, including longitudinal, rung, and effective diagonal links.  The factor $(-1)^{\widehat n_a}$ represents the local
$\mathbb Z_2$ matter charge, i.e., the fermion parity at site $a$.
The physical Hilbert space is defined by the local Gauss-law
constraint
\begin{equation}
	\widehat G_a|\Psi_{\rm phys}\rangle
	=
	|\Psi_{\rm phys}\rangle
	\label{eq:GaussConstraint}
\end{equation}
at {\it every} site $a$. This constraint belongs to the candidate
dynamical theory and is not imposed on the frozen Hartree--Fock
solutions discussed in Secs.~II and III.

The same operator $\widehat G_a$ that defines the physical subspace
also generates the local $\mathbb Z_2$ gauge transformation at site
$a$. To see this explicitly, using the fermion-parity relation
\begin{equation}
(-1)^{\widehat n_a}\widehat c_{a\sigma}
=
-\widehat c_{a\sigma}(-1)^{\widehat n_a},
\end{equation}
one finds
\begin{equation}
\widehat G_a
\widehat c_{a\sigma}
\widehat G_a^{-1}
=
-\widehat c_{a\sigma}.
\end{equation}
At the same time, because $\widehat G_a$ contains
$\widehat\tau_{ab}^{\,x}$ for every link $(a,b)$ incident on site
$a$, and
\begin{equation}
\widehat\tau_{ab}^{\,x}
\widehat\tau_{ab}^{\,z}
\widehat\tau_{ab}^{\,x}
=
-\widehat\tau_{ab}^{\,z},
\end{equation}
the corresponding link variable transforms as
\begin{equation}
\widehat G_a
\widehat\tau_{ab}^{\,z}
\widehat G_a^{-1}
=
-\widehat\tau_{ab}^{\,z}.
\end{equation}
Thus, a gauge transformation generated at site $a$ changes the sign
of the matter field at $a$ and of every $\mathbb Z_2$ link variable
incident on that site.

More generally, independent application of the local gauge generators
at different sites gives
\begin{equation}
\widehat c_{a\sigma}
\longrightarrow
\epsilon_a\widehat c_{a\sigma},
\qquad
\widehat{\tau}^{\,z}_{ab}
\longrightarrow
\epsilon_a\widehat{\tau}^{\,z}_{ab}\epsilon_b,
\qquad
\epsilon_a=\pm1.
\label{eq:latticeGaugeTransformation}
\end{equation}
The transformation generated by $\widehat G_a$ alone corresponds to
$\epsilon_a=-1$ and $\epsilon_b=+1$, and therefore reproduces
$\widehat\tau_{ab}^{\,z}\to-\widehat\tau_{ab}^{\,z}$.

The transformation law in
Eq.~(\ref{eq:latticeGaugeTransformation}) ensures that the local gauge
factors cancel in gauge-covariant matter--link combinations. For
example,
\begin{equation}
\widehat c_{a\sigma}^{\dagger}
\widehat\tau_{ab}^{\,z}
\widehat c_{b\sigma}
\end{equation}
is invariant, since the factors $\epsilon_a$ and $\epsilon_b$ from
the matter fields cancel those carried by the link variable. The same
cancellation applies to all link-dressed matter terms, and hence
$\widehat H_{\rm m}$ is gauge invariant.

The electric-field operator $\widehat{\tau}^{\,x}_{ab}$ is also
gauge invariant. In particular,
\begin{equation}
\widehat{G}_a
\widehat{\tau}^{\,x}_{ab}
\widehat{G}_a^{-1}
=
\widehat{\tau}^{\,x}_{ab},
\end{equation}
and similarly for a gauge transformation generated at site $b$.
A term proportional to $\widehat{\tau}^{\,x}_{ab}$ can therefore
generate quantum fluctuations of the corresponding
$\widehat{\tau}^{\,z}_{ab}$ variable while preserving the local
$\mathbb Z_2$ gauge symmetry.

The gauge invariance of the triangular bond-product operator,
discussed above in terms of the cancellation of local gauge factors,
can equivalently be expressed in terms of the Gauss-law generator.
Since each vertex of the triangular contour is incident on exactly
two of its three links, the sign changes generated by
$\widehat G_a$ cancel pairwise, giving
\begin{equation}
	\widehat G_a
	\widehat P_{\triangle,\alpha,p}
	\widehat G_a^{-1}
	=
	\widehat P_{\triangle,\alpha,p},
\end{equation}
or equivalently,
\begin{equation}
	[\widehat G_a,\widehat P_{\triangle,\alpha,p}]=0.
\end{equation}
We refer to $\widehat P_{\triangle,\alpha,p}$ as a
gauge-invariant triangular bond-product operator rather than as an
elementary plaquette-flux operator, because its diagonal link
represents an effective higher-order process rather than a direct
hopping link of the microscopic ladder.

\textcolor{black}{The triangular bond-product term is one example of the more general
gauge invariance of the candidate effective Hamiltonian. All terms in
$\widehat H_{\rm eff}$ commute with the local gauge generators and
therefore preserve the Gauss-law physical subspace:
\begin{equation}
	[\widehat H_{\rm eff},\widehat G_a]=0
\end{equation}
at every site $a$.}

The enlarged Hilbert space, its matter--link basis, and the
projection onto physical Gauss-law states are discussed in
Appendix~\ref{sect:hilbert_space}.

\section{Similarities and Differences Between the Disordered Two-Leg Ladder and 
Quantum Spin Liquids}\label{Diff}

It is useful to delineate both the similarities and the differences between the emergent $\mathbb Z_2$ gauge structure identified in the disordered two-leg ladder and the conventional $\mathbb Z_2$ gauge structure of a quantum spin liquid. The two systems share important structural features associated with a local $\mathbb Z_2$ gauge structure, while differing substantially in their microscopic origins and physical realizations. These similarities and differences are particularly evident in the roles of gauge-field fluctuations, disorder, localization, and fractionalized excitations.

In a conventional magnet, interactions generally favor symmetry-breaking states, such as N\'{e}el order. A quantum spin liquid can arise when quantum fluctuations prevent such ordering and preserve a highly entangled quantum state down to zero temperature. In a parton description, representing the physical spins in terms of auxiliary fractionalized degrees of freedom enlarges the Hilbert space and introduces a local gauge redundancy. A mean-field ansatz may reveal a residual $\mathbb Z_2$ gauge structure, but an unprojected parton mean-field state does not, in general, represent the physical topologically ordered state. The physical-state constraint must ultimately be imposed, and the associated gauge-field fluctuations must be taken into account.

In a deconfined $\mathbb Z_2$ phase, emergent gauge charges, such as spinons, can be separated to arbitrarily large distances without an interaction energy that grows with their separation. The $\mathbb Z_2$ flux excitations, or visons~\cite{senthil2000}, remain gapped and uncondensed, and the ground state exhibits intrinsic topological order. In a confined phase, by contrast, separating two gauge charges produces a finite string tension and an energy cost that increases with their separation. Correspondingly, vison condensation destroys the deconfined $\mathbb Z_2$ topological phase and confines the fractionalized gauge charges.

The situation in the disordered two-leg ladder is qualitatively different. In particular, localization of the $e/2$ fractional charges should not be confused with gauge confinement. Localization refers to the suppression of spatial propagation by disorder, whereas confinement refers to an interaction energy that grows with the separation of gauge charges. The $e/2$ fractional charges in the two-leg ladder are deconfined in the energetic sense that their interaction energy does not increase with their separation, while disorder localizes them spatially. Thus, localization and deconfinement can coexist, and localization of the electronic states is not, by itself, incompatible with the finite topological entanglement entropy of the interacting many-body ground state. Moreover, disorder nucleates localized semions directly in the ground state, in contrast to conventional quantum spin liquids, where anyons are typically regarded as excitations above a topologically ordered ground state. If the disorder becomes sufficiently strong, however, the spectral gap closes and the fractionalized phase is no longer stable.

A further distinction concerns the microscopic origin of the gauge structure. In the disordered two-leg ladder, localized semions, a finite topological entanglement entropy, and an emergent $\mathbb Z_2$ bond structure are identified within the Hartree--Fock description of the electronic ground state. The gauge-invariant figure-eight product directly diagnoses the reorganization of the bond structure associated with the localized fractional charges, while the triangular bond products provide complementary local information. Unlike a parton mean-field construction, the Hartree--Fock state is formulated directly in terms of the physical electronic degrees of freedom and does not arise from an enlarged auxiliary Hilbert space requiring projection onto the physical subspace.

In both quantum spin liquids and two-leg ladders, a dynamical $\mathbb Z_2$ gauge theory can be formulated in terms of $\mathbb Z_2$ link variables subject to a local Gauss-law constraint.
It is striking that systems with such different microscopic origins nevertheless exhibit closely related $\mathbb Z_2$ gauge structures. This common structure suggests that disordered two-leg electron ladders and quantum spin liquids may share a deeper underlying connection despite their very different microscopic realizations.




\section{Conclusion}\label{Conclu}

In this work, we have uncovered an emergent $\mathbb Z_2$ gauge structure in the self-consistent bond correlations of disordered two-leg electron ladders. The reliability of the Hartree--Fock description in the regime considered here is supported by independent bosonization~\cite{yang2025} and MPS-DMRG calculations~\cite{kim2022}. The signs of the Hartree--Fock bond expectation values transform as $\mathbb Z_2$ link variables under local sign transformations of the fermion operators: individual bond signs are gauge dependent, whereas appropriate products around closed contours are gauge invariant. Within the Hartree--Fock description, these link variables form an effectively frozen background rather than independently fluctuating quantum gauge degrees of freedom.

A central result is the direct correlation between localized
fractional charges and this gauge-invariant bond structure. In the
disordered two-leg ladder, the figure-eight bond product provides a
particularly clear diagnostic: it takes the value $+1$ within
regions containing localized pairs of fractional charges and $-1$
outside them. Thus, fractionalization is accompanied by a
characteristic gauge-invariant reorganization of the effective
diagonal bond structure, while the nearest-neighbor bond signs
remain unchanged.

The triangular bond products provide complementary local
gauge-invariant information about the emergent bond structure. In the
two-leg ladder, the two products $P_{\triangle,L,p}$ and
$P_{\triangle,R,p}$ are defined on triangular contours containing an
effective diagonal link together with an adjacent rung and
longitudinal link. Their appearance in the frozen Hartree--Fock bond
structure motivates the corresponding triangular-product terms in the
candidate dynamical theory. A closely related correlation between
localized fractional charges and the gauge-invariant bond structure
is found in disordered zigzag graphene nanoribbons, where the two
triangular products $P_{\triangle,A}$ and $P_{\triangle,B}$ are formed
entirely from effective next-nearest-neighbor bonds.

Motivated by this frozen gauge-invariant bond structure, we have also
suggested a phenomenological dynamical extension in which the bond signs
are promoted to quantum $\mathbb Z_2$ link variables subject to a
local Gauss-law constraint. The resulting gauge-invariant Hamiltonian
incorporates quantum link fluctuations, conventional plaquette fluxes,
and triangular bond-product terms associated with the effective
diagonal bonds. The Gauss-law constraint selects the physical matter--link sector,
while gauge-invariant products around closed contours characterize
the corresponding bond structure.
Such dynamical effects may become increasingly important as the
excitation gap is reduced and fluctuations neglected at the
Hartree--Fock level become significant.

The two-leg ladders \textcolor{black}{and zigzag graphene nanoribbons are not described through parton construction, Kitaev's Majorana representation, Chern--Simons field theory, or an underlying lattice gauge theory. Thus 
deriving the emergent \(\mathbb Z_2\) gauge structure, its dynamics, and its effective couplings directly from the disordered  Hubbard ladder remains an important unresolved problem.} Such a derivation could clarify the connection between the localized \(e/2\) charges and the gauge-invariant reorganization of the bond structure, as well as determine how the figure-eight and triangular bond-product operators emerge in the low-energy theory. More importantly, it could establish whether the localized fractionalized semions remain stable when the bond signs, which are frozen in the Hartree--Fock description, are allowed to fluctuate quantum mechanically. This question may become particularly important near gap closing, where gauge fluctuations can become stronger and the Hartree--Fock approximation less reliable.

More broadly, the emergence of a \(\mathbb Z_2\) gauge structure despite the microscopic differences suggests a previously unrecognized connection between disordered nanostructures and quantum spin liquids. Exploring this connection may deepen our understanding of intrinsic topological order.

\begin{acknowledgements}
H.-A.L acknowledges the financial support from the Institute for Basic Science, Republic of Korea (IBS-R027-D1).
\end{acknowledgements}

\bibliography{references.bib}

@book{montvay1994,
  author  = {Montvay, I. and M\"unster, G.},
  title   = {Quantum Fields on a Lattice},
   publisher = {Cambridge University Press},
  address   = {Cambridge},
  year      = {1994},
  journal = {Int. J. Mod. Phys. B},
  volume  = {6},
  pages   = {25}
}

@article{zhang1992,
  author  = {Zhang, S.-C.},
  title   = {Fractional quantum Hall effect and Chern--Simons gauge theories},
  journal = {Int. J. Mod. Phys. B},
  volume  = {6},
  pages   = {25},
  year    = {1992}
}

@article{kitaev2003,
  author  = {Kitaev, A. Yu.},
  title   = {Fault-tolerant quantum computation by anyons},
  journal = {Annals of Physics},
  volume  = {303},
  pages   = {2--30},
  year    = {2003},
  doi     = {10.1016/S0003-4916(02)00018-0}
}

@article{metavitsiadis2017,
  author  = {Metavitsiadis, Alexandros and Brenig, Wolfram},
  title   = {Thermal transport in a one-dimensional $\mathbb{Z}_2$ spin liquid},
  journal = {Phys. Rev. B},
  volume  = {96},
  pages   = {041115(R)},
  year    = {2017},
  doi     = {10.1103/PhysRevB.96.041115}
}

@article{Kane1992,
  author  = {Kane, C. L. and Fisher, Matthew P. A.},
  title   = {Transport in a one-channel Luttinger liquid},
  journal = {Physical Review Letters},
  volume  = {68},
  pages   = {1220--1223},
  year    = {1992},
  doi     = {10.1103/PhysRevLett.68.1220}
}

@article{Furusaki1993,
  author  = {Furusaki, Akira and Nagaosa, Naoto},
  title   = {Single-barrier problem and Anderson localization in a one-dimensional interacting electron system},
  journal = {Physical Review B},
  volume  = {47},
  pages   = {4631--4643},
  year    = {1993},
  doi     = {10.1103/PhysRevB.47.4631}
}

@article{lihaldane,
  author  = {Li, Hui and Haldane, F. D. M.},
  title   = {Entanglement Spectrum as a Generalization of Entanglement Entropy:
             Identification of Topological Order in Non-Abelian Fractional
             Quantum Hall Effect States},
  journal = {Phys. Rev. Lett.},
  volume  = {101},
  pages   = {010504},
  year    = {2008},
  doi     = {10.1103/PhysRevLett.101.010504}
}

@article{haldane1991,
  author  = {Haldane, F. D. M.},
  title   = {``Fractional Statistics'' in Arbitrary Dimensions:
             A Generalization of the Pauli Principle},
  journal = {Phys. Rev. Lett.},
  volume  = {67},
  pages   = {937--940},
  year    = {1991},
  doi     = {10.1103/PhysRevLett.67.937}
}

@article{jeong2019,
  author  = {Jeong, Y. H. and Yang, S.-R. Eric and Cha, M.-C.},
  title   = {Soliton fractional charge of disordered graphene nanoribbon},
  journal = {J. Phys.: Condens. Matter},
  volume  = {31},
  pages   = {265601},
  year    = {2019},
  doi     = {10.1088/1361-648X/ab146b}
}

@article{yang2020,
  author  = {Yang, S.-R. Eric and Cha, Min-Chul and Lee, Hye Jeong and Kim, Young Heon},
  title   = {Topologically ordered zigzag nanoribbon: {$e/2$} fractional edge charge, spin-charge separation, and ground-state degeneracy},
  journal = {Phys. Rev. Research},
  volume  = {2},
  pages   = {033109},
  year    = {2020},
  doi     = {10.1103/PhysRevResearch.2.033109}
}

@article{dunne1999,
  author        = {Dunne, Gerald V.},
  title         = {Aspects of Chern--Simons Theory},
  journal       = {Les Houches Summer School in Theoretical Physics},
  year          = {1999},
  eprint        = {hep-th/9902115},
  archivePrefix = {arXiv},
  primaryClass  = {hep-th}
}

@article{wen1991,
  author  = {Wen, X.-G.},
  title   = {Mean-field theory of spin-liquid states with finite energy gap and topological orders},
  journal = {Phys. Rev. B},
  volume  = {44},
  pages   = {2664--2672},
  year    = {1991},
  doi     = {10.1103/PhysRevB.44.2664}
}

@article{moessner2001,
  author  = {Moessner, R. and Sondhi, S. L.},
  title   = {Resonating valence bond phase in the triangular lattice quantum dimer model},
  journal = {Phys. Rev. Lett.},
  volume  = {86},
  pages   = {1881--1884},
  year    = {2001},
  doi     = {10.1103/PhysRevLett.86.1881}
}

@article{moessner2002,
  author  = {Moessner, R. and Sondhi, S. L. and Fradkin, E.},
  title   = {Short-ranged resonating valence bond physics, quantum dimer models, and {Ising} gauge theories},
  journal = {Phys. Rev. B},
  volume  = {65},
  pages   = {024504},
  year    = {2002},
  doi     = {10.1103/PhysRevB.65.024504}
}

@article{balents2002,
  author  = {Balents, L. and Fisher, M. P. A. and Girvin, S. M.},
  title   = {Fractionalization in an easy-axis {Kagome} antiferromagnet},
  journal = {Phys. Rev. B},
  volume  = {65},
  pages   = {224412},
  year    = {2002},
  doi     = {10.1103/PhysRevB.65.224412}
}

@book{fradkin2021,
  author    = {Fradkin, Eduardo},
  title     = {Quantum Field Theory: An Integrated Approach},
  publisher = {Princeton University Press},
  address   = {Princeton, NJ},
  year      = {2021}
}

@article{yang2025,
  author  = {Yang, S.-R. Eric and Lee, Hyun Cheol and Le, Hoang-Anh and Lee, In-Hwan},
  title   = {Instantons and topological order in two-leg electron ladders: A universality class},
  journal = {Phys. Rev. B},
  volume  = {111},
  pages   = {205144},
  year    = {2025},
  doi     = {10.1103/PhysRevB.111.205144}
}

@article{heeger1988,
  author  = {Heeger, A. J. and Kivelson, S. and Schrieffer, J. R. and Su, W.-P.},
  title   = {Solitons in conducting polymers},
  journal = {Rev. Mod. Phys.},
  volume  = {60},
  pages   = {781--850},
  year    = {1988},
  doi     = {10.1103/RevModPhys.60.781}
}

@book{yang2023,
  author    = {Yang, S.-R. Eric},
  title     = {Topologically Ordered Zigzag Nanoribbon: $e/2$ Fractionally Charged Anyons and Spin-Charge Separation},
  publisher = {World Scientific},
  address   = {Singapore},
  year      = {2023},
  doi       = {10.1142/13013}
}

@book{yang2027,
  author    = {Yang, S.-R. Eric},
  title     = {An Introduction to Anyons and Topological Quantum Computing},
  publisher = {World Scientific},
  address   = {Singapore},
  year      = {2027 (to be published)},
  doi       = {10.1142/13013}
}

@article{wen2002,
  author  = {Wen, Xiao-Gang},
  title   = {Quantum orders and symmetric spin liquids},
  journal = {Phys. Rev. B},
  volume  = {65},
  pages   = {165113},
  year    = {2002},
  doi     = {10.1103/PhysRevB.65.165113}
}

@article{savary2017,
  author  = {Savary, Lucile and Balents, Leon},
  title   = {Quantum spin liquids: a review},
  journal = {Rep. Prog. Phys.},
  volume  = {80},
  number  = {1},
  pages   = {016502},
  year    = {2017},
  doi     = {10.1088/0034-4885/80/1/016502}
}

@article{wegner1971,
  author  = {Wegner, Franz J.},
  title   = {Duality in generalized {I}sing models and phase transitions without local order parameters},
  journal = {J. Math. Phys.},
  volume  = {12},
  pages   = {2259--2272},
  year    = {1971},
  doi     = {10.1063/1.1665530}
}

@article{senthil2000,
  author  = {Senthil, T. and Fisher, Matthew P. A.},
  title   = {{$Z_2$} gauge theory of electron fractionalization in strongly correlated systems},
  journal = {Phys. Rev. B},
  volume  = {62},
  pages   = {7850--7881},
  year    = {2000},
  doi     = {10.1103/PhysRevB.62.7850}
}

@article{kogut1975,
  author  = {Kogut, John and Susskind, Leonard},
  title   = {Hamiltonian formulation of {W}ilson's lattice gauge theories},
  journal = {Phys. Rev. D},
  volume  = {11},
  pages   = {395--408},
  year    = {1975},
  doi     = {10.1103/PhysRevD.11.395}
}

@article{read1991,
  author  = {Read, N. and Sachdev, Subir},
  title   = {Large-{$N$} expansion for frustrated quantum antiferromagnets},
  journal = {Phys. Rev. Lett.},
  volume  = {66},
  pages   = {1773--1776},
  year    = {1991},
  doi     = {10.1103/PhysRevLett.66.1773}
}

@article{le2026,
  author  = {Le, Hoang-Anh and Lee, Hyun Cheol and Yang, S.-R. Eric},
  title   = {Quantum Entanglement of Anyonic Charges and Emergent Spacetime Geometry},
  journal = {New J. Phys.},
  volume  = {28},
  pages   = {013504},
  year    = {2026},
  doi     = {10.1088/1367-2630/ae3a0b}
}

@article{Kitaev,
  author  = {Kitaev, Alexei and Preskill, John},
  title   = {Topological entanglement entropy},
  journal = {Phys. Rev. Lett.},
  volume  = {96},
  pages   = {110404},
  year    = {2006},
  doi     = {10.1103/PhysRevLett.96.110404}
}

@article{Kitaev2006,
  author  = {Kitaev, Alexei},
  title   = {Anyons in an exactly solved model and beyond},
  journal = {Ann. Phys.},
  volume  = {321},
  number  = {1},
  pages   = {2--111},
  year    = {2006},
  doi     = {10.1016/j.aop.2005.10.005}
}

@article{zhang1989,
  author  = {Zhang, S. C. and Hansson, T. H. and Kivelson, S.},
  title   = {Effective-field-theory model for the fractional quantum {H}all effect},
  journal = {Phys. Rev. Lett.},
  volume  = {62},
  pages   = {82--85},
  year    = {1989},
  doi     = {10.1103/PhysRevLett.62.82}
}

@article{lopez1991,
  author  = {Lopez, Ana and Fradkin, Eduardo},
  title   = {Fractional quantum {H}all effect and {C}hern--{S}imons gauge theories},
  journal = {Phys. Rev. B},
  volume  = {44},
  pages   = {5246--5262},
  year    = {1991},
  doi     = {10.1103/PhysRevB.44.5246}
}

@article{kim2022,
  author  = {Kim, Young Heon and Lee, Hye Jeong and Lee, Hyun-Yong and Yang, S.-R. Eric},
  title   = {New disordered anyon phase of doped graphene zigzag nanoribbon},
  journal = {Sci. Rep.},
  volume  = {12},
  pages   = {14551},
  year    = {2022},
  doi     = {10.1038/s41598-022-18731-6}
}

@article{wen1990,
  author  = {Wen, X. G.},
  title   = {Topological orders in rigid states},
  journal = {Int. J. Mod. Phys. B},
  volume  = {4},
  number  = {2},
  pages   = {239--271},
  year    = {1990},
  doi     = {10.1142/S0217979290000139}
}

@article{jackiw1976,
  author  = {Jackiw, R. and Rebbi, C.},
  title   = {Solitons with fermion number 1/2},
  journal = {Phys. Rev. D},
  volume  = {13},
  pages   = {3398--3409},
  year    = {1976},
  doi     = {10.1103/PhysRevD.13.3398}
}

@article{kogut1979,
  author  = {Kogut, John B.},
  title   = {An introduction to lattice gauge theory and spin systems},
  journal = {Rev. Mod. Phys.},
  volume  = {51},
  pages   = {659--713},
  year    = {1979},
  doi     = {10.1103/RevModPhys.51.659}
}

@article{levin2006,
  author  = {Levin, Michael and Wen, Xiao-Gang},
  title   = {Detecting topological order in a ground state wave function},
  journal = {Phys. Rev. Lett.},
  volume  = {96},
  pages   = {110405},
  year    = {2006},
  doi     = {10.1103/PhysRevLett.96.110405}
}

@article{dagotto1996,
  author  = {Dagotto, Elbio and Rice, T. M.},
  title   = {Surprises on the way from one- to two-dimensional quantum magnets: The ladder materials},
  journal = {Science},
  volume  = {271},
  number  = {5249},
  pages   = {618--623},
  year    = {1996},
  doi     = {10.1126/science.271.5249.618}
}

@article{balents1996,
  author  = {Balents, Leon and Fisher, Matthew P. A.},
  title   = {Weak-coupling phase diagram of the two-chain {H}ubbard model},
  journal = {Phys. Rev. B},
  volume  = {53},
  pages   = {12133--12141},
  year    = {1996},
  doi     = {10.1103/PhysRevB.53.12133}
}

@article{leinaas1977,
  author  = {Leinaas, J. M. and Myrheim, J.},
  title   = {On the theory of identical particles},
  journal = {Nuovo Cimento B},
  volume  = {37},
  pages   = {1--23},
  year    = {1977},
  doi     = {10.1007/BF02727953}
}

@article{wilczek1982,
  author  = {Wilczek, Frank},
  title   = {Quantum mechanics of fractional-spin particles},
  journal = {Phys. Rev. Lett.},
  volume  = {49},
  pages   = {957--959},
  year    = {1982},
  doi     = {10.1103/PhysRevLett.49.957}
}

@article{lin1998,
  author  = {Lin, Hsiu-Hau and Balents, Leon and Fisher, Matthew P. A.},
  title   = {Exact {SO(8)} symmetry in the weakly-interacting two-leg ladder},
  journal = {Phys. Rev. B},
  volume  = {58},
  pages   = {1794--1825},
  year    = {1998},
  doi     = {10.1103/PhysRevB.58.1794}
}

\appendix

\section{Enlarged Hilbert Space and Physical States}
\label{sect:hilbert_space}

The candidate dynamical theory contains both fermionic matter and
dynamical $\mathbb Z_2$ link degrees of freedom. Its enlarged Hilbert
space is
\begin{equation}
\mathcal H_{\rm enlarged}
=
\mathcal H_{\rm m}\otimes\mathcal H_{\rm link},
\end{equation}
where $\mathcal H_{\rm m}$ is the fermionic matter Hilbert space and
$\mathcal H_{\rm link}$ is the Hilbert space of the dynamical
$\mathbb Z_2$ link variables. The latter includes the longitudinal
and rung links of the microscopic ladder, as well as the effective
diagonal links introduced in the candidate dynamical theory. Each
link carries a two-state quantum degree of freedom, represented by
the eigenvalues $\tau_q^z=\pm1$, while
$\widehat{\tau}_q^x$ generates quantum transitions between these two
link states.

\subsection{Matter--Link Basis}

For spin-$1/2$ fermions, the local occupation basis at site $a$ is
\begin{equation}
|n_a\rangle
\in
\left\{
|0\rangle_a,\,
|\uparrow\rangle_a,\,
|\downarrow\rangle_a,\,
|\uparrow\downarrow\rangle_a
\right\},
\end{equation}
corresponding to total occupation numbers $n_a=0,1,1,2$,
respectively. A many-body matter configuration is therefore
\begin{equation}
|\{n\}\rangle_{\rm m}
=
|n_1\rangle
\otimes
|n_2\rangle
\otimes\cdots\otimes
|n_{N_s}\rangle,
\end{equation}
where $N_s$ is the total number of lattice sites.

The dynamical $\mathbb Z_2$ link Hilbert space is
\begin{equation}
\mathcal H_{\rm link}
=
\bigotimes_{\lambda\in\mathcal L}\mathcal H_\lambda,
\end{equation}
where $\mathcal L$ denotes the set of all dynamical longitudinal,
rung, and effective diagonal links of the ladder. Each link
$\lambda$ carries a two-dimensional Hilbert space
\begin{equation}
\mathcal H_\lambda
=
{\rm span}\{|+\rangle_\lambda,|-\rangle_\lambda\}
\simeq\mathbb C^2.
\end{equation}
We choose the $\widehat{\tau}_\lambda^z$ eigenbasis,
\begin{equation}
\widehat{\tau}_\lambda^{\,z}
|\tau_\lambda\rangle
=
\tau_\lambda|\tau_\lambda\rangle,
\qquad
\tau_\lambda=\pm1,
\end{equation}
while $\widehat{\tau}_\lambda^x$ interchanges the two link states.
A configuration of all dynamical links is then
\begin{equation}
|\{\tau\}\rangle_{\rm link}
=
|\tau_1\rangle
\otimes
|\tau_2\rangle
\otimes\cdots\otimes
|\tau_{N_{\rm link}}\rangle .
\end{equation}
A basis state of the enlarged Hilbert space
is consequently
\begin{equation}
|\{n\},\{\tau\}\rangle
=
|\{n\}\rangle_{\rm m}
\otimes
|\{\tau\}\rangle_{\rm link}.
\label{eq:matterlinkbasis}
\end{equation}
The triangular and plaquette bond products do not introduce
additional Hilbert-space factors, since their corresponding
gauge-invariant operators are composite operators constructed from
the link variables already contained in $\mathcal H_{\rm link}$.

\subsection{Gauss-Law Constraint and Physical States}

A general state in the enlarged Hilbert space can be expanded as
\begin{equation}
|\Psi\rangle
=
\sum_{\{n\},\{\tau\}}
C_{\{n\},\{\tau\}}\,
|\{n\}\rangle_{\rm m}
\otimes
|\{\tau\}\rangle_{\rm link}.
\label{eq:enlargedstate}
\end{equation}
The physical states are selected from this enlarged Hilbert space by
the local Gauss-law constraint Eq.~\eqref{eq:GaussConstraint}
where $\widehat G_a$ is given by Eq.~\eqref{eq:GaussGenerator}.

Its action on the matter--link basis is particularly transparent.
The fermion-parity operator contributes $(-1)^{n_a}$, while each
$\widehat{\tau}_\lambda^x$ reverses the
$\widehat{\tau}_\lambda^z$ eigenvalue of a dynamical link incident
on site $a$. Thus,
\begin{equation}
\widehat G_a
|\{n\},\{\tau\}\rangle
=
(-1)^{n_a}
|\{n\}\rangle_{\rm m}
\otimes
|\{\tau^{(a)}\}\rangle_{\rm link},
\label{eq:GaussAction}
\end{equation}
where
\begin{equation}
\tau_\lambda^{(a)}
=
\begin{cases}
-\tau_\lambda, & \lambda\ni a,\\
\phantom{-}\tau_\lambda, & \lambda\not\ni a.
\end{cases}
\end{equation}

For example, if three dynamical links meet at site $a$ and their
initial configuration is
\begin{equation}
|\tau_1,\tau_2,\tau_3\rangle
=
|+,-,+\rangle,
\end{equation}
then
\begin{equation}
\widehat G_a
\left(
|n_a\rangle\otimes|+,-,+\rangle
\right)
=
(-1)^{n_a}
|n_a\rangle\otimes|-,+,-\rangle.
\label{eq:GaussExample}
\end{equation}
Thus, $\widehat G_a$ leaves the local occupation unchanged while
multiplying the state by its fermion parity and reversing all
$\mathbb Z_2$ link variables incident on site $a$.

The physical Hilbert space is the subspace of
$\mathcal H_{\rm enlarged}$ satisfying the local Gauss-law constraint
Eq.~\eqref{eq:GaussConstraint} at every site $a$. Since
$\widehat G_a^2=\widehat I$, the eigenvalues of $\widehat G_a$ are
$g_a=\pm1$. For an eigenstate $|\psi_{g_a}\rangle$,
\begin{equation}
\widehat G_a|\psi_{g_a}\rangle
=
g_a|\psi_{g_a}\rangle.
\end{equation}
The physical Gauss-law sector corresponds to $g_a=+1$. The projector
onto this local physical sector is therefore
\begin{equation}
\mathcal P_a
=
\frac{1+\widehat G_a}{2}.
\end{equation}
Its action on an eigenstate is
\begin{equation}
\mathcal P_a|\psi_{g_a}\rangle
=
\frac{1+g_a}{2}|\psi_{g_a}\rangle
=
\begin{cases}
|\psi_{g_a}\rangle, & g_a=+1,\\[2mm]
0, & g_a=-1.
\end{cases}
\end{equation}
Thus, $\mathcal P_a$ retains the $g_a=+1$ component and annihilates
the $g_a=-1$ component.

Because the local generators commute,
$[\widehat G_a,\widehat G_b]=0$, the constraints can be imposed
simultaneously at all sites, giving the global projector
\begin{equation}
\mathcal P_G
=
\prod_a\mathcal P_a
=
\prod_a\frac{1+\widehat G_a}{2}.
\end{equation}
A physical state can therefore be obtained from a state
$|\Psi\rangle\in\mathcal H_{\rm enlarged}$ by projection,
\begin{equation}
|\Psi_{\rm phys}\rangle
=
\mathcal P_G|\Psi\rangle.
\end{equation}
Physical states are, in general, superpositions of different
matter--link configurations satisfying the Gauss-law constraint.
Gauge-invariant products around closed contours then provide
observables characterizing their link configurations.




\end{document}